\documentclass[%
 reprint,
bibnotes,
 amsmath,amssymb,
 aps,
prl,
]{revtex4-2}
\usepackage{svg}
\usepackage{braket}

\usepackage{graphicx}
\usepackage{dcolumn}
\usepackage{bm}

\begin{document}

\preprint{APS/123-QED}

\title{Interaction-enabled coherent control of collective spin excitations in a spinor Bose-Einstein condensate}

\author{Julia T. Cohen\textsuperscript{1}}
\author{Shane Carter\textsuperscript{1}}
\author{Ashika Zhang\textsuperscript{1}}
\author{Siddhant Doshi\textsuperscript{1}}
\author{Thai Hoang\textsuperscript{2}}
\author{Michael S. Chapman\textsuperscript{1}}\email{mchapman@gatech.edu}
\affiliation{%
 \textsuperscript{1}School of Physics, Georgia Institute of Technology, Atlanta, GA 30332, U.S.A.
 }%
 
\affiliation{%
 \textsuperscript{2}NASA Jet Propulsion Laboratory, Pasadena, CA 91011, U.S.A.
 }%

\date{\today}

\begin{abstract}

We demonstrate interaction-enabled quantum control in a ferromagnetic spin-1 Bose-Einstein condensate of $^{87}$Rb. By modulating the quadratic Zeeman energy near the natural spin-mixing frequency, we directly excite coherent collective spin oscillations. The external modulation does not induce spin transfer directly; instead, spin-dependent collisions convert the time-dependent displacement of the many-body ground state into coherent motion. The resulting dynamics exhibit resonant amplification, off-resonant beating, and a frequency response consistent with a driven harmonic oscillator. We further observe that the driven oscillations remain coherent significantly longer than free spin-mixing oscillations due to reduced sensitivity to atom-number fluctuations. These results establish Hamiltonian modulation as a tool for coherent control in interacting many-body quantum systems.
\end{abstract}

\maketitle


\section{\label{sect1}Introduction}

Quantum control is central to the development of quantum science and technology, enabling the preparation, manipulation, and readout of coherent quantum states for applications ranging from precision sensing to quantum information processing. In most quantum platforms, control is implemented through direct coupling of external fields to degrees of freedom of individual particles. In atomic systems, this typically takes the form of resonant Rabi rotations or Ramsey interferometry, where electromagnetic fields drive transitions between internal states \cite{rabiSpaceQuantizationGyrating1937, ramseyMolecularBeamResonance1950}. To access the full many-body Hilbert space, however, interactions are essential, providing a route toward quantum control by coupling many-body states that are inaccessible through single-particle operations alone. In ultracold atomic gases, collisional interactions between atoms have enabled investigations of a broad range of important problems including collective motional excitations of quantum gases \cite{jinCollectiveExcitationsBoseEinstein1996, mewesCollectiveExcitationsBoseEinstein1996}, bosonic and fermionic lattice simulators \cite{grossQuantumSimulationsUltracold2017},  bosonic Josephson junctions (BJJs) \cite{raghavanCoherentOscillationsTwo1999, albiezDirectObservationTunneling2005}, and interacting quantum spin systems.   \cite{chaiMagneticSolitonsSpin12020a, dellerObservationSineGordonlikeSolitons2026a, bakkali-hassaniRealizationTownesSoliton2021, chang_coherent_2005}.

Spinor Bose-Einstein condensates provide a particularly rich setting for interaction-enabled quantum control. In these systems, spin-dependent collisions coherently couple internal spin states while preserving total magnetization, producing collective many-body dynamics governed by nonlinear spin-spin interactions \cite{hoSpinorBoseCondensates1998}. These interactions have been utilized in experimental studies of atomic squeezed vacuum generation, spontaneous symmetry breaking, quantum phase transitions, and analogs of quantum field dynamics \cite{mao_quantum-enhanced_2023,hamley_spin-nematic_2012-1, strobel_fisher_2014,gross_atomic_2011,wrubel_spinor_2018,peise_satisfying_2015,zou_scheme_2006,bookjansStrongQuantumSpin2011,pezze_heralded_2019,xu_efficient_2019,grossNonlinearAtomInterferometer2010,zou_beating_2018,zou_quantum_2004}.

Combining such intrinsic interactions with external modulation has proven to be a powerful technique for the exploration and manipulation of cold-atom systems in single traps, double-well potentials and optical lattices \cite{michaelMovingPistonDynamical2019b, wangPeriodicModulationEffect2006,jiFloquetEngineeringBosonic2022, boukobzaNonlinearPhaseDynamics2010, linEngineeringPonderomotivePotential2025, creffieldSachdevYeKitaevPhysicsHubbard2026}.  Recent work in spinor BECs has also shown that external modulation can be used to produce new dynamical phenomena, including parametric excitation and Shapiro-like resonances \cite{hoangParametricExcitationSqueezing2016b, evrardRelaxationHysteresisShapiro2019a,imaeda_spin-wave_2021, langeCreationEntangledAtomic2018a}. In parametric excitation, the modulation distorts the energy contours of the phase space while leaving the equilibrium point unchanged, resulting in a parametric resonance at twice the mode frequency. 

In this work, we demonstrate an interaction-enabled direct (rather than parametric) excitation mechanism in a ferromagnetic spin-1 Bose-Einstein condensate of $^{87}$Rb. By modulating the quadratic Zeeman energy near the natural frequency of spin-mixing oscillations, we create coherent collective spin oscillations. In contrast to conventional single-particle driving, this method relies fundamentally on the interplay between modulation of an external parameter and intrinsic spin-dependent collisions. The resulting dynamics are well-described by a driven nonlinear oscillator, establishing a direct analogy between classical resonant excitation and coherent many-body spin control. We observe resonant amplification, off-resonant beating, and long-lived driven oscillations whose coherence exceeds that of freely evolving oscillations due to reduced sensitivity to atom-number fluctuations. 
These results demonstrate a new tool for coherent control in interacting many-body quantum systems using Hamiltonian tuning. More broadly, they illustrate how interactions can be leveraged not merely as a source of entanglement, but as an active resource for accessing and controlling collective degrees of freedom.

\section{\label{sec:sect2}Driven Spin-Fraction Oscillations}

\begin{figure}
    \includegraphics[width=0.48\textwidth]{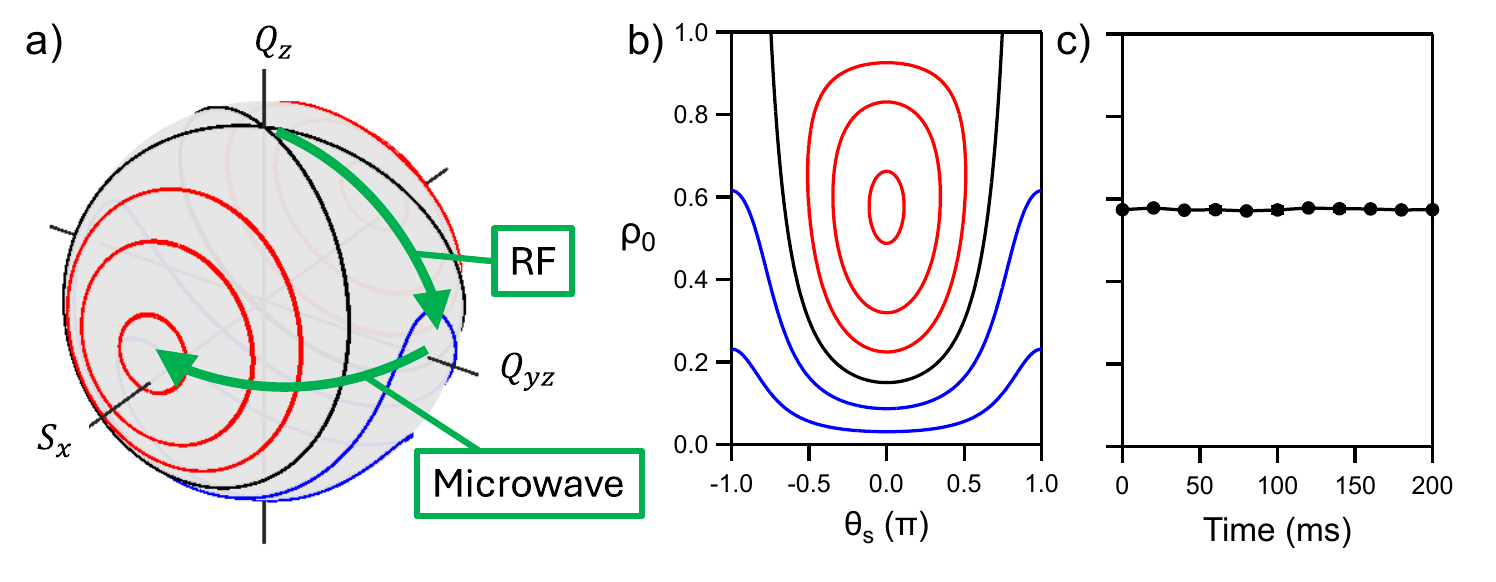} 
    \caption{a) A representation of the phase space of a spin-1, $\braket{S_z}=0$, ferromagnetic BEC at $q=0.3|c|$ on the spin-nematic sphere \cite{hamley_spin-nematic_2012-1}. Energy contours are shown in blue ($\mathcal{E}>0$) and red ($\mathcal{E}<0$) with the separatrix ($\mathcal{E}=0$) shown in black. The green arrows show the effect of the RF and microwave rotations used to prepare the system at equilibrium. b) A projection of this sphere in $\rho_0$ and $\theta_s$. c) An example of the BEC prepared in equilibrium and allowed to freely evolve, showing no spin oscillations.}
    \label{fig:fig1}
\end{figure}

In a spin-1 Bose-Einstein condensate, coherent spin-mixing collisions which reversibly change the Zeeman states of pairs of atoms result in a variety of interesting dynamics, including oscillations of the internal state populations around an equilibrium value \cite{lawQuantumSpinsMixing1998a, goldsteinQuantumTheoryAtomic1999, puSpinmixingDynamicsSpinor1999b, raghavanPropertiesSpinorBose2000, ohmiBoseEinsteinCondensationInternal1998}. We focus on a condensate in the single-mode regime, where the spatial degree of freedom is effectively frozen and the BEC may be described solely by its spin state. At the quantum level, this involves the spin ($S_i$) and nematic ($Q_{ij}$) operators, which may be conceived of as the axes for a ``spin-nematic" sphere (depicted in Fig. \ref{fig:fig1}(a)). At the mean field level, the condensate may be described by a reduced set of collective variables corresponding to the internal spin populations and their relative phases \cite{kawaguchiSpinorBoseEinstein2012, stamper-kurnSpinorBoseGases2013}. For a condensate with conserved longitudinal magnetization $\braket{S_z}=0$, the relevant degrees of freedom reduce to the fractional population in the $m_F=0$ state, $\rho_0$, and a combination of the phases of the three Zeeman states ($\theta_{-1}, \theta_0, \theta_1$) known as the spinor phase $\theta_s = \theta_{+1}+\theta_{-1}-2\theta_0$. The corresponding phase space is a projection of the spin-nematic sphere, shown in Fig \ref{fig:fig1}(b)).

These variables obey Hamiltonian dynamics governed by the mean-field spin energy
\begin{equation}
H = c\rho_0\left[(1-\rho_0)+(1-\rho_0)\cos\theta_s\right] + q(1-\rho_0)
\label{Ham}
\end{equation}
where $c$ is the spin-dependent interaction energy, determined by the condensate density and s-wave scattering length, and $q$ is the quadratic Zeeman energy \cite{kawaguchiSpinorBoseEinstein2012, yi_single-mode_2002, romano_population_2004, zhangCoherentSpinMixing2005}. The first term arises entirely from spin-dependent collisional interactions and provides the nonlinear coupling between spin populations, while the second term represents the externally tunable magnetic contribution. For ferromagnetic ($c<0$) species, such as $^{87}$Rb, in the low field broken-axisymmetry regime ($q<2|c|$), minimization of Eq. (\ref{Ham}) yields the ground state coordinates $\rho_0=(1+q/2|c|)/2\equiv\rho_g$ and $\theta_s=0$. The energy contours resulting from this Hamiltonian are depicted in Fig. \ref{fig:fig1}(a-b). Expanding the Hamiltonian to second order in $\tilde\rho=\rho_0-\rho_g$ and $\theta_s$ around the ground state and allowing $q$ to have the time-dependence $q(t)=q_0+q_\text{mod}\sin\omega t$ yields (ignoring constant terms)
\begin{equation} \label{eq:2nd_order}
H \approx -2c\tilde\rho^2 - \frac{c}{2}\rho_g(1-\rho_g)\theta_s^2-q_\text{mod}\sin(\omega t)\tilde\rho
\end{equation}

Using the equations $\dot{\tilde\rho}=-(2/\hbar)(\partial H/\partial \theta_s)$ and $\dot{\theta_s}=-(2/\hbar)(\partial H/\partial \tilde\rho)$, we obtain
\begin{align} \label{eq:eom}
\frac{d^2}{dt^2}\tilde\rho(t)+\omega_0^2\tilde\rho(t)=A_{\text{drive}}\sin\omega t
\end{align}
where we have defined
\begin{align}
    \omega_0^2&=\frac{4c^2-q^2}{\hbar^2}\\
    A_{\text{drive}}&=\Big(1-\frac{q^2}{4c^2}\Big)\Big(\frac{|c|}{\hbar}\Big)\Big(\frac{q_{\text{mod}}}{\hbar}\Big)
\end{align}
We now have an equation of motion for $\tilde\rho(t)$ of the same form as that for a driven simple harmonic oscillator (SHO). Thus, we should be able to drive oscillations in $\rho_0$ (and $\theta_s$) by modulating $q$ at a resonant or near-resonant frequency. In general, Eq. (\ref{eq:eom}) has a solution which is a sum of sinusoids at the oscillator frequency $\omega_0$ and the drive frequency $\omega$ \cite{landau_1976}:
\begin{align} \label{eq:DHO_solution}
    \tilde\rho(t)=\beta\sin(\omega_0t+\phi)+\frac{A_{\text{drive}}}{\omega_0^2-\omega^2}\sin(\omega t)
\end{align}
where $\beta$ and $\phi$ are constants. We can use this to predict the evolution of $\rho_0$ as long as higher-order terms in the evolution remain small. 

The essential mechanism of control explored here is the  modulation of the quadratic Zeeman energy,  implemented by varying the applied magnetic field.
In the absence of interactions ($c=0$), this modulation would simply shift the relative energies of the spin states and would not induce spin transfer, because the quadratic Zeeman Hamiltonian is diagonal in the Zeeman basis. Spin-dependent collisions fundamentally alter this situation. Through the interaction term, changes in $q$ modify the location of the many-body ground state in phase space. The condensate is therefore continuously displaced from equilibrium by the modulation, and the collisional dynamics convert this displacement into coherent motion of the collective spin variables. The drive couples not to individual atoms, but to an interaction-defined collective mode.

\section{Results}

\begin{figure*}
    \includegraphics[width=1\textwidth]{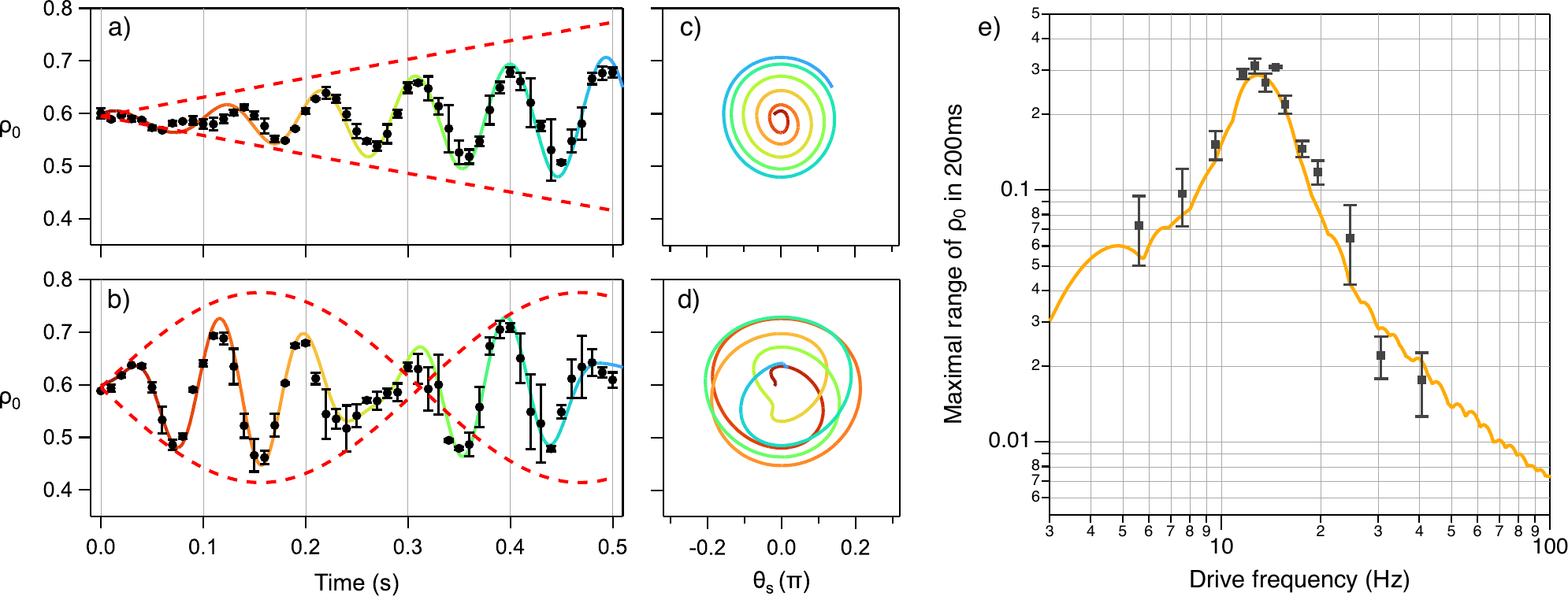} 
    \caption{\label{fig:resbluespec} Solid lines show simulation results. Points are experimental data. Dashed lines show oscillation envelopes predicted by the simple oscillator model. a \& c) Resonant driving at 10\% $q$ of the system prepared in the low field ground state. The oscillations grow linearly in time. b \& d) Off-resonant driving at 50\% $q$ of the system. $\omega_0$ and $\omega$ mix to create a beat frequency at $|\omega_0-\omega|$. e) The excitation spectrum of the driven system. The maximal range of $\rho_0$ within 200 ms of driving is used as a proxy for twice the amplitude and the maximum excitation away from the ground state. The data show a peak near the expected resonance frequency $\omega_0$.}
\end{figure*}

A Bose-Einstein condensate of approximately $4\times10^4$ $^{87}$Rb atoms is prepared in the $F=1$ hyperfine manifold and confined in a crossed optical dipole trap. The trap confinement is sufficiently tight to suppress spatial spin excitations and domain formation, ensuring the validity of the single-mode approximation. We measured the spin-mixing energy of the system $|c|/h$ to generally be in the range of 5.5 to 7 Hz. The condensate is initially prepared with all atoms in the $m_F=0$ Zeeman state at a chosen magnetic field (typically $\approx175$ mG). To observe the spin dynamics of the condensate, the spin populations are measured after a varying evolution time using Stern-Gerlach separation during time-of-flight and fluorescence imaging, from which the fractional population $\rho_0$ is extracted. For the data presented in this letter, we took the average of three measurements unless otherwise stated.

The condensate is prepared in the mean-field ground state with a combination of RF and microwave pulses as shown in \ref{fig:fig1}(a) (described further in the Supplemental Information), and we verify that the condensate is prepared close to the ground state by checking that $\rho_0$ shows negligible evolution over a couple hundred milliseconds (see Fig. 1(c)). Once the condensate has been prepared in the ground state, we drive oscillations by modulating the magnetic field at a frequency $\omega$ such that the quadratic Zeeman coefficient, $q\propto B^2$, undergoes sinusoidal oscillations with a selected amplitude $q_{\text{mod}}$ around the original value $q_0$.

For small oscillations, the evolution in our system should approximately satisfy Eq. (\ref{eq:eom}). For a resonantly driven oscillation ($\omega=\omega_0$) starting from the ground state (($\tilde\rho(0)=0$ and $\tfrac{d}{dt}\tilde\rho(0)=0$)), Eq. (\ref{eq:eom}) has the solution
\begin{align} \label{eq:res_sol}
    \tilde\rho(t)=A_\text{drive}\frac{t}{2\omega_0}\cos(\omega_0 t)
\end{align}
with the oscillation amplitude growing linearly in time at the rate $A_\text{drive}/2\omega_0$. If we instead assume a near-resonant drive frequency ($\omega\approx\omega_0$), then the system exhibits a characteristic beat-note structure associated with interference between the natural and driven responses. This is described by the approximate solution
\begin{align} \label{eq:quasires_sol}
    \tilde\rho(t)\approx\frac{1}{2}\Big(1+\frac{\omega}{\omega_0}\Big)\frac{A_{\text{drive}}}{\omega_0^2-\omega^2}\cos\big(\frac{\omega+\omega_0}{2}t\big)\sin\big(\frac{\omega-\omega_0}{2}t\big)
\end{align}

As shown in Fig. \ref{fig:resbluespec}, the measured oscillations do exhibit the anticipated behaviors. For resonant excitation (Fig. \ref{fig:resbluespec}(a)), the observed evolution of $\rho_0$ shows the expected linear growth of the oscillation envelope, with the growth of the oscillation occurring at approximately the predicted rate $A_\text{drive}/2\omega_0$. The oscillation shows some irregularities near the beginning and the growth of the oscillation falls slightly short of the expected rate, which we attribute primarily to imperfect state preparation (numerical simulations indicate that the anharmonicity of the system should have little effect for these parameters). Simulations which take into account the imperfect preparation of the initial state show good agreement with the data.

When the modulation frequency is detuned from resonance by a few Hz (Fig. \ref{fig:resbluespec}(b)), we again observe the expected behavior qualitatively, though a good quantitative match requires including anharmonic effects due to the large modulation employed for this data. The amplitude of the beat-note predicted according to the simple oscillator model, Eq. (\ref{eq:quasires_sol}), is in approximate but imperfect agreement with the data. This discrepancy can corrected by accounting for the anharmonicity of the system, which gives a prediction that matches the data well. We attribute the small variation in initial state preparation between the resonant and detuned data to slow experimental drifts over the course of the day.

To map out the frequency response of the collective mode, we vary the drive frequency over a broad range and measure the maximum oscillation amplitude over a $200$ ms window. The resulting response, shown in Fig. \ref{fig:resbluespec}(e), exhibits a clear resonance centered near the natural spin-mixing frequency. The measured spectrum shows good agreement with the prediction obtained from the driven harmonic oscillator model. Small deviations from this analytical solution are due to the persistence of the inhomogeneous solution and aliasing from the fixed excitation time. This single resonance provides a direct spectroscopic probe of the collective spin mode and illustrates an important contrast with parametric excitation methods, which generally show a resonance at each even multiple of the characteristic frequency of the system.

\begin{figure}
    \includegraphics[width=0.48\textwidth]{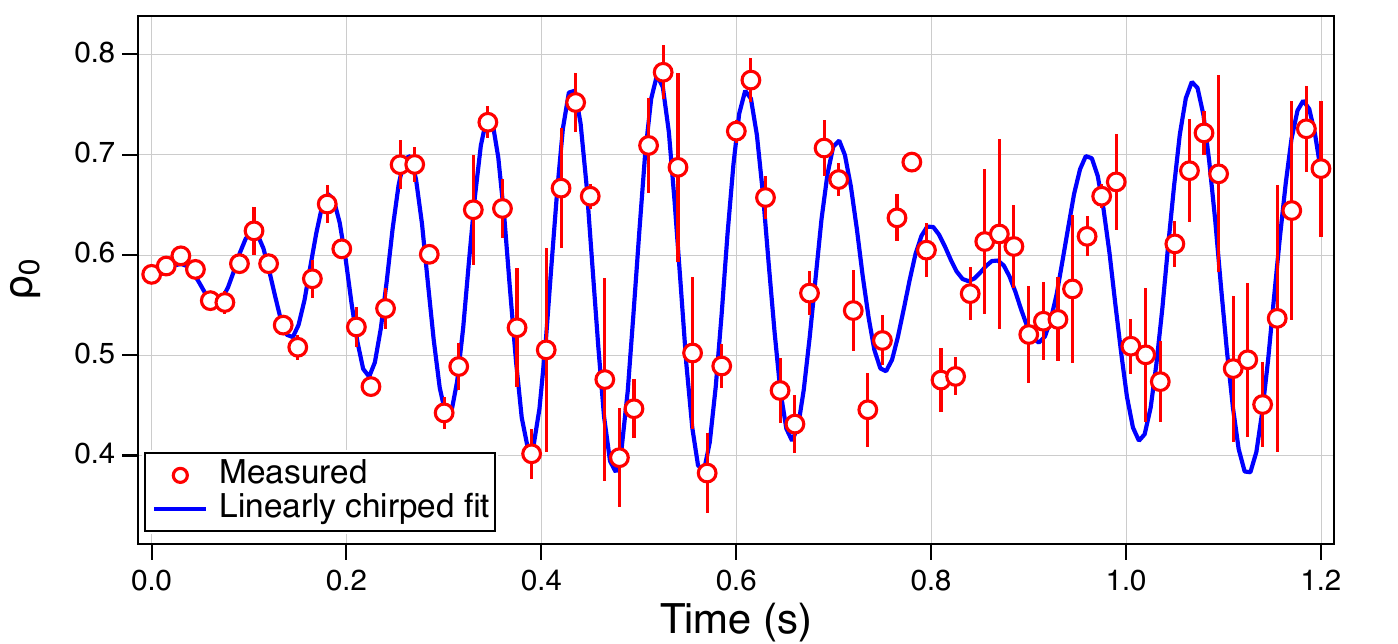}
    \caption{\label{fig:bigbeat} Driven oscillation ($24\%$ $q$ modulation at 13.6 Hz) requiring a more complicated description due to atom loss effects. The line shown is a beat-note function with linearly chirped frequencies which has been fitted to the data.}
\end{figure}

\begin{figure*}
    \includegraphics[width=0.85\textwidth]{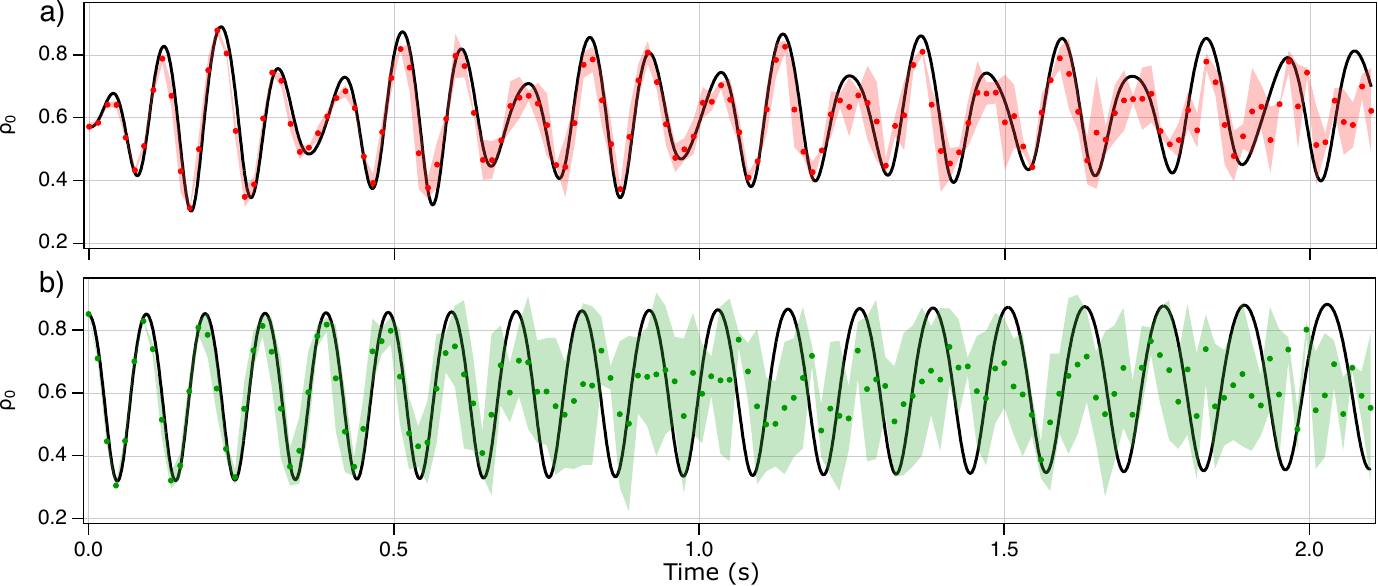}
    \caption{\label{fig:driv_vs_free}a) Driven ($60\%$ $q$ modulation at 13 Hz) vs b) free oscillations. Despite having similar overall amplitudes, the free oscillation becomes dephased more quickly than the driven oscillation.}
\end{figure*}

When measuring driven oscillations over longer time spans, it becomes necessary to take into account corrections resulting from the loss of atomic population from the trap due to collisions with background gas in the vacuum chamber and three-body recombination (the overall lifetime of the condensate in the trap was measured to be $\sim2$ seconds). One may account for these complications with full simulations of the mean-field equations with an exponentially decreasing value of $|c|$ (since $N$ decreases approximately exponentially and $|c|\propto N^{2/5}$ in the Thomas-Fermi limit; see Supplemental Info for details), but, on a purely phenomenological level, we also saw some success fitting more complicated oscillations to a simple beat-note equation with linearly chirped frequencies; see Fig. \ref{fig:bigbeat}.

\begin{figure}
    \centering
    \includegraphics[width=0.9\linewidth]{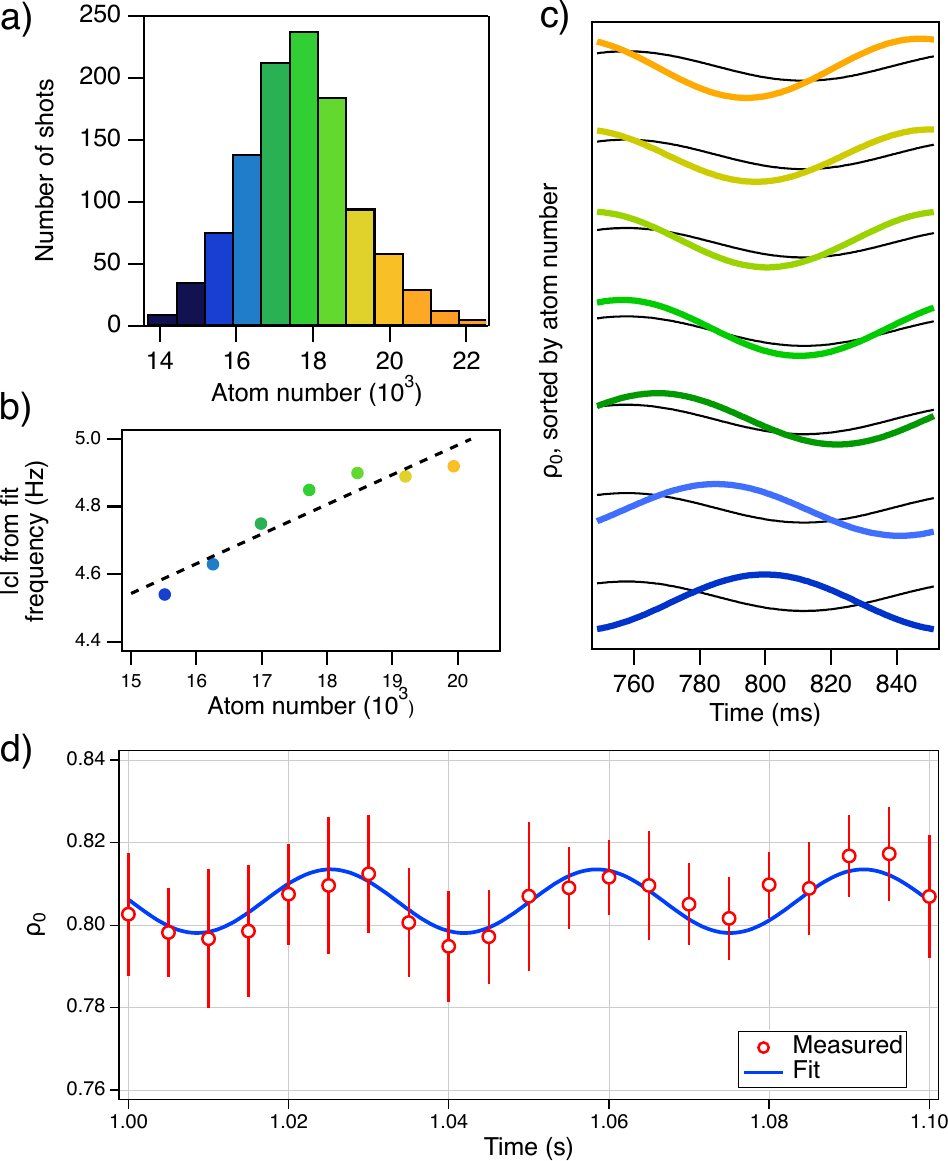}
    \caption{\label{fig:dephase}a-c) Analysis of free oscillation dephasing by binning a large set of data by atom number, indicating that the dephasing is due to atom number variation in the condensate between experimental runs. d) Measurement of a highly-detuned driven oscillation ($17.5\%$ $q$ modulation at 30 Hz) after the free component of the solution has dephased, leaving a simple sinusoid representing purely the driven portion of the driven harmonic oscillator solution.}
\end{figure}

Notably, the driven oscillations observed here show a persistence at longer times significantly better than free oscillations of comparable amplitude, as illustrated in Fig. \ref{fig:driv_vs_free}. 
In fact, it is the fairly quick dephasing of the free oscillations in Fig. \ref{fig:driv_vs_free}(b) which really calls for explanation. 
Quantum noise and the natural anharmonicity of the system should cause dephasing on long timescales, but cannot account for the speed of the dephasing which we observed. Analysis of a set of $\sim1000$ data points for a free oscillation at long evolution time, where the expected oscillation was almost entirely washed out by noise, showed that the oscillation visibility could be recovered by binning the data by measured atom number and analyzing each bin individually; this result is shown in Fig. \ref{fig:dephase}. Furthermore, the sine fit for each bin showed a monotonic phase shift with atom number. From this, we conclude that the dephasing of free oscillations in our system arises primarily from the $10\%$ shot-to-shot variations in atom number between experimental runs, which slightly shifts the frequency for each measurement and leads to almost complete dephasing at evolution times on the scale of a second.

This also explains the greater resistance to dephasing displayed by the driven oscillations. Because the motion is a sum of two sinusoids, only one of which depends on the atoms number, variations in atom number do not totally dephase the oscillation at longer evolution times. At times for which the free part of the solution has entirely dephased, it is still possible to observe the remaining sinusoidal oscillation at $\omega$ by averaging out the noise from the dephased free oscillation. This is demonstrated in Fig. \ref{fig:dephase}(d), where we observe the expected small oscillation at the highly detuned drive frequency after almost total dephasing of the free oscillation.

\section{Conclusion}

In contrast to standard single-particle control techniques, the method explored here hinges upon using an externally tuned field to couple to a collective mode defined by interactions. The key result is the demonstration that these interaction-defined modes can be coherently controlled through external Hamiltonian modulation. The interactions here act as an active resource for quantum control, rather than simply a source of nonlinear dynamics.

In spinor condensates, this approach may provide new routes for generating entangled states, enhancing spin squeezing, and implementing robust control protocols for quantum metrology. More broadly, the principles demonstrated here may extend to other interacting quantum platforms where coherent many-body control is an essential ingredient for future quantum technologies. 

In short, we have demonstrated coherent generation and control of collective spin excitations in a ferromagnetic spin-1 BEC through modulation of the quadratic Zeeman energy. The resulting dynamics exhibit the characteristic behavior of a driven harmonic oscillator, including resonant amplification, off-resonant beating, and well-defined resonance spectroscopy. These results show that many-body interactions can serve not only as a source of entanglement, but as a controllable resource for accessing and manipulating collective quantum degrees of freedom.

This work was supported by the
National Science Foundation under Grant No. PHY-2110467 and the JPL Strategic University Research Partnerships (SURP) Program,

\bibliography{ShaneBib_2}

\end{document}